\documentclass[aps,pra,12pt,final,notitlepage,oneside,onecolumn,
 nobibnotes,nofootinbib,superscriptaddress,noshowpacs,centertags]{revtex4-2}
\usepackage[T1]{fontenc}
\usepackage{lmodern,microtype}
\usepackage{amsmath,amssymb,graphicx}
\usepackage[hidelinks]{hyperref}
\ifdefined\JournalReview
 \usepackage{setspace}
 \AtBeginDocument{\doublespacing}

\fi
\newcommand{\dd}{\mathrm d}
\newcommand{\GeV}{\,\mathrm{GeV}}
\newcommand{\ReferenceTitle}[1]{\ifdefined\JournalReview\else``#1,''\fi}
\begin{document}
\title{Finite wave-packet effects on neutrino Leggett--Garg-type violations in matter}
\author{Konstantin Stankevich}
\email{kl.stankevich@physics.msu.ru}
\affiliation{%
	Department of Theoretical Physics, Faculty of Physics, Lomonosov Moscow State University, 119992 Moscow, Russia
}
\author{Alexander Studenikin}
\email{studenik@srd.sinp.msu.ru}
\affiliation{%
	Department of Theoretical Physics, Faculty of Physics, Lomonosov Moscow State University, 119992 Moscow, Russia
}
\affiliation{%
	Department of Physics of Particles and Extreme States of Matter, Faculty of Physics, Lomonosov Moscow State University, 119992 Moscow, Russia
}
\affiliation{  Branch of Lomonosov Moscow State University in Sarov, 607328 Russia} 
   \affiliation{ National Centre for Physics and Mathematics, Sarov 607182, Russia}

\author{Degang Wang}
\email{derekwangdg@gmail.com}
\affiliation{%
	Department of Theoretical Physics, Faculty of Physics, Lomonosov Moscow State University, 119992 Moscow, Russia
}
\date{December 14, 2026}
\begin{abstract}
We study finite wave-packet effects on neutrino Leggett--Garg-type
violations in matter, with and without non-standard interactions.
Energy and distance scans are compared in a two-flavour model.
A larger energy width smooths the energy spectrum and suppresses
oscillatory violations over long distances. This effect is clearer
at 1 GeV than at 2.5 GeV. The local correction can have either
sign because it also depends on the oscillation phase.
\end{abstract}
\maketitle
\enlargethispage{-\baselineskip}

\section{Introduction}

Neutrino oscillations exhibit quantum interference over macroscopic
distances. A neutrino produced with a
definite flavour is a superposition of propagation eigenstates. Their
relative phases change during propagation, giving oscillatory flavour
probabilities. These probabilities can also be used to study quantum
correlations. Leggett--Garg inequalities
concern correlations at different times \cite{Leggett1985,Emary2014}.
Their classical bounds follow from the assumptions that the measured
quantity has a definite value and can be measured without affecting
its later evolution.

For neutrinos, flavour detection generally consumes the particle, so
repeated measurements of the same neutrino are difficult.
Leggett--Garg-type inequalities (LGtI) can instead be constructed from
transition probabilities, with stationarity relating the correlations
to the separation between measurements. Formaggio
\textit{et al.}\ used ensembles of neutrinos at different energies in
an analysis of MINOS data \cite{Formaggio2016}. Naikoo \textit{et al.}\
examined the distinction between stationary and more general
three-flavour correlations \cite{Naikoo2019}. We use LGtI for the
stationary quantity studied here.

In matter, coherent forward scattering changes the Hamiltonian, and hence the
mixing amplitude and oscillation phase. This is the basis of the
Mikheyev--Smirnov--Wolfenstein (MSW) matter effect
\cite{Wolfenstein1978,Mikheyev1985}. Even a uniform medium can therefore
shift the energy ranges of a violation. In the plane-wave limit,
coherent matter effects do not damp oscillations.

Non-standard interactions (NSI) describe additional neutrino couplings
\cite{Ohlsson2013}. In propagation,
diagonal NSI change the relative matter potential, while off-diagonal
NSI add flavour mixing. Both can modify the size and location of
LGI or LGtI violations. Sarkar and Dixit studied temporal and spatial
correlations with NSI \cite{Sarkar2021}, and Shafaq and Mehta found
enhanced LGI violations for appropriate NSI parameters
\cite{Shafaq2021}. An enhancement is therefore possible, but is not
a universal consequence of adding NSI.

In the ideal plane-wave limit, there is no damping from packet separation.
A localized neutrino has a finite energy spread.
The packets associated with different propagation eigenstates can
gradually separate, reducing their overlap and damping the oscillations.
Blasone \textit{et al.}\ studied wave-packet effects on other quantum
markers, including Bell--CHSH correlations
\cite{Blasone2021}. The intrinsic energy uncertainty of a packet and
the energy resolution of a detector are different physical inputs,
although both can damp measured spectra
\cite{Akhmedov2022}.

Matter also changes propagation coherence. The eigenvalue gap sets
the oscillation phase, while its energy dependence determines how
rapidly the phases within a packet spread \cite{PortoSilva2021}.
Consequently, a changed oscillation pattern need not imply an equally
large change in the coherence length. Energy spectra locate the
violation regions, while distance scans show how the structure
is retained or washed out during propagation.

Here we examine this interplay in a two-flavour, uniform-matter model.
We compare standard matter with one fixed real NSI benchmark, using
the same Hamiltonian for the oscillation phase and finite-width effects.
Energy and distance scans illustrate how these effects together
change the LGtI violation pattern.

\section{Model}

We use two-flavour evolution with $\nu_x$ denoting the second flavour
state, constant matter density and electron fraction, and real
propagation NSI.

In the basis $(\nu_e,\nu_x)$, the trace-subtracted real Hamiltonian is
\begin{equation}
 H'=\frac12\begin{pmatrix}-z&x\\x&z\end{pmatrix},\qquad
 x=\delta\sin2\theta+2Vr,\qquad
 z=\delta\cos2\theta-V(1+q),
 \label{eq:h}
\end{equation}
where $\delta=\Delta m^2/(2E)$, $V=\sqrt2G_FN_e$,
$q=\epsilon_{ee}-\epsilon_{xx}$ and
$r=\mathrm{Re}\,\epsilon_{ex}$. Both NSI parameters vanish for
standard matter.
Writing $\Omega=(x^2+z^2)^{1/2}$ and
$\mathcal A=x^2/\Omega^2$, we obtain
\begin{equation}
 P^{\rm PW}_{ex}(\ell,E)=\mathcal A(E)\sin^2[\Omega(E)\ell/2].
 \label{eq:p}
\end{equation}
We use natural units. Assigning flavour values $+1$ to $\nu_e$ and
$-1$ to $\nu_x$ gives a dichotomic observable. For equal propagation
intervals, the stationary
construction $C(\ell)=1-2P_{ex}(\ell)$ gives
\begin{equation}
 K_3(E,L)=2C(L)-C(2L)=1-4P_{ex}(L)+2P_{ex}(2L).
 \label{eq:k}
\end{equation}
The LGtI bound is $K_3\leq1$. A large transition probability at
one distance alone does not determine a violation.

We assume coherent production and detection and focus on the loss
of propagation coherence. In a stationary setting, this can be
described by averaging the plane-wave probability over the packet
energy spectrum \cite{PortoSilva2021,Akhmedov2022}.
We use a normalized Gaussian distribution on positive energy:
\begin{equation}
 w_E(E')=\frac{\exp[-(E'-E)^2/(2\sigma_E^2)]}
 {\sqrt{2\pi}\sigma_E\Phi(E/\sigma_E)},\qquad E'>0,
 \quad
 \overline K_3(E,L)=\int_0^\infty\dd E'\,w_E(E')K_3^{\rm PW}(E',L),
 \label{eq:average}
\end{equation}
where $\Phi$ is the standard normal cumulative distribution.
The same energy distribution is used for $L$ and $2L$.

For a narrow spectrum, the damping can be estimated from
\begin{equation}
 D_\ell=\exp[-(\ell/L_{\rm coh})^2],\qquad
 L_{\rm coh}=\frac{\sqrt2}{\sigma_E|\dd\Omega/\dd E|}.
 \label{eq:damping}
\end{equation}
The coherence length sets the distance over which packet effects
become important. A larger energy width gives a shorter coherence
length for a fixed gap derivative. In position space, it corresponds
to a shorter packet that loses overlap sooner.
The plotted curves are calculated
from Eq.~\eqref{eq:average}.

\section{Energy spectra}

The inputs are $\Delta m^2=2.5\times10^{-3}\,\mathrm{eV}^2$,
$\theta=9.5^\circ$, $\rho=2.85\,\mathrm{g\,cm^{-3}}$ and $Y_e=0.5$.
With $N_e=Y_e\rho/m_p$, these give
$V=1.080\times10^{-13}\,\mathrm{eV}$.
We compare standard matter with the illustrative NSI benchmark B,
$(q,r)=(0.77561,-0.09548)$, which is not a fit to oscillation data.

The energy widths are $\sigma_E=0.025$ and $0.075\GeV$.
For a minimum-uncertainty Gaussian,
$\sigma_x=\hbar c/(2\sigma_E)$ gives spatial widths
$3.95\times10^{-15}$ and $1.32\times10^{-15}\,\mathrm m$,
respectively. These are intrinsic packet widths, whose values depend
on the production process \cite{Jones2015}. Here they are illustrative,
with no particular source specified. They are held fixed while the central energy
is scanned, so the ratio $\sigma_E/E$ is larger at lower energies.

\begin{figure}[!ht]
 \centering\includegraphics[width=\linewidth]{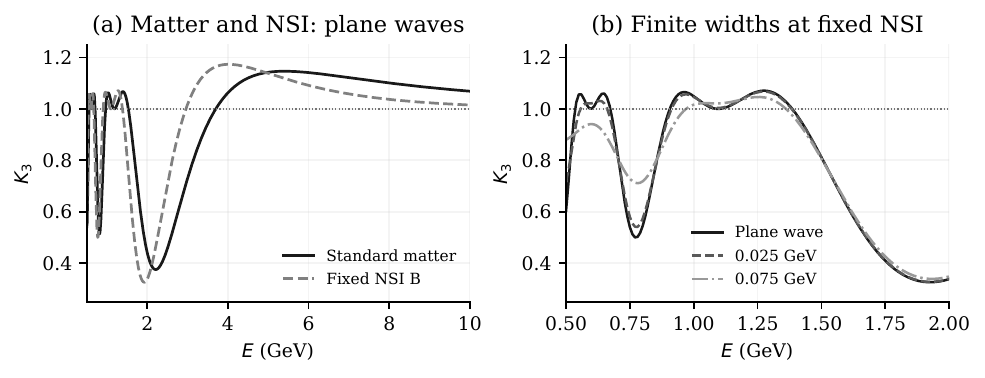}
 \caption{Energy spectra at $L=1300\,\mathrm{km}$.
 (a) Standard matter and fixed NSI B in the plane-wave limit.
 (b) Low-energy structure at B for plane waves and two energy
 widths. The dotted line marks $K_3=1$.}
 \label{fig:energy}
\end{figure}

Figure~\ref{fig:energy} compares the energy spectra at
$L=1300\,\mathrm{km}$. In the plane-wave limit, B changes the
main maximum from $1.14652$ at $5.408\GeV$ in standard matter
to $1.17342$ at $4.022\GeV$.
At B, $\sigma_E=0.075\GeV$ gives $1.17302$ at $4.028\GeV$.
The main maximum is nearly retained, while the low-energy
oscillations are clearly smoothed. The latter vary rapidly across
the packet energy range and are more sensitive to the averaging.

\ifdefined\JournalReview\else\clearpage\fi
\section{Distance dependence}

We vary $L$ from zero to $10000\,\mathrm{km}$ at fixed energies
1 and $2.5\GeV$. The density is uniform throughout.
Here $L$ is the interval in Eq.~\eqref{eq:k}, which also includes
the probability at $2L$. This is a scan of propagation scales
in an ideal medium; the density is not intended to describe
an Earth trajectory at every distance.

For $\sigma_E=0.075\GeV$, the estimated coherence lengths are
about $3000\,\mathrm{km}$ at $1\GeV$ and $19000\,\mathrm{km}$
at $2.5\GeV$ for both matter choices. Reducing the energy width
to $0.025\GeV$ increases these scales by a factor of three.

\begin{figure}[t]
 \centering\includegraphics[width=\linewidth]{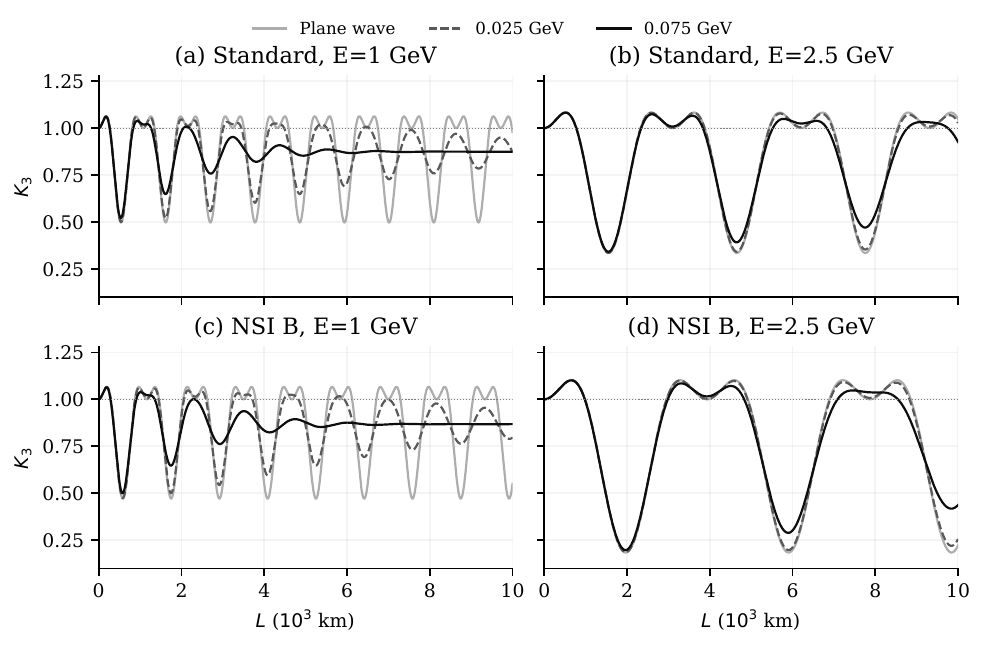}
 \caption{Distance dependence in a uniform medium.
 The top row shows standard matter and the bottom row fixed
 NSI B; columns correspond to 1 and $2.5\GeV$.
 Light solid, dashed and black solid curves denote plane waves,
 $\sigma_E=0.025\GeV$ and $0.075\GeV$, respectively.
 The dotted line marks $K_3=1$.}
 \label{fig:length}
\end{figure}

Figure~\ref{fig:length} shows the distance dependence.
At $1\GeV$, the larger energy width suppresses the oscillatory
violation pattern. At long distances the result approaches
$1-\langle\mathcal A\rangle$, about 0.874 in standard matter
and 0.868 at B, both below the bound.
The smaller energy width retains more oscillatory structure.
At $2.5\GeV$ the damping is weaker over the same length range.

Standard matter and B have similar coherence lengths at these
energies. Their different oscillation patterns mainly reflect
changes in phase and mixing. For $\sigma_E=0.075\GeV$, the largest
absolute correction at B is about 0.397 at $1\GeV$ and
0.233 at $2.5\GeV$ over the scanned lengths.

The correction $\overline K_3-K_3^{\rm PW}$ can have either sign.
At B, $E=1\GeV$ and $\sigma_E=0.075\GeV$, it changes from
$-0.1115$ at $2500\,\mathrm{km}$ to $+0.3237$ at
$7500\,\mathrm{km}$. The phase spread grows with distance,
while the contributions at $L$ and $2L$ oscillate with different phases.
Smoothing can lower a peak but raise a trough relative to the
plane-wave curve. A larger correction to $K_3$ therefore does
not necessarily mean a larger violation. The relevant comparison
is with the bound $K_3=1$.

\ifdefined\JournalReview\else\fi
\noindent\begin{minipage}{\linewidth}
\section{Conclusions}

In this two-flavour study, NSI change the energy spectrum and
finite packet width smooths its oscillations. Longer propagation
makes the difference between the two energy widths clearer.
At $1\GeV$ the larger width leads towards a nonviolating
phase-averaged value, while $2.5\GeV$ retains more structure.
The local correction can increase or decrease $K_3$ depending
on the phase. Both energy width and propagation distance shape
the LGtI pattern.

\section*{Acknowledgement}
This work is supported in the framework of the State
project “Science” by the Ministry of Science and Higher
Education of the Russian Federation under the contract
075-15-2024-541.
\end{minipage}

\ifdefined\JournalReview\else\clearpage\fi

\ifdefined\JournalReview
 \clearpage
 \input{figure_captions.tex}
 \clearpage
\fi
\end{document}